\documentclass[%
 reprint,
 amsmath,amssymb,
 aps,prb,superscriptaddress
]{revtex4-2}

\usepackage{graphicx}% Include figure files
\usepackage{dcolumn}% Align table columns on decimal point
\usepackage{bm}% bold math
\usepackage{hyperref}% add hypertext capabilities
\usepackage{physics}
\usepackage{bbm}% mathbb on numbers
\usepackage{xcolor}

\usepackage{nicefrac}
\usepackage{braket}

\begin{document}

\title{Critical behavior of two-dimensional Heisenberg magnets with easy-axis and easy-plane single-ion anisotropy}

\author{Ivo A. Gabrovski}
 \email{ivo.gabrovski@unige.ch}
 \affiliation{Department of Quantum Matter Physics, University of Geneva, 24 quai Ernest-Ansermet, 1211 Geneva, Switzerland}
 \affiliation{Geneva Quantum Center, University of Geneva, 1211 Geneva, Switzerland}
\author{Yanis Wenger}
 \affiliation{Department of Quantum Matter Physics, University of Geneva, 24 quai Ernest-Ansermet, 1211 Geneva, Switzerland}
\author{Louk Rademaker}
 \affiliation{Department of Quantum Matter Physics, University of Geneva, 24 quai Ernest-Ansermet, 1211 Geneva, Switzerland}%
 \affiliation{Geneva Quantum Center, University of Geneva, 1211 Geneva, Switzerland}
 \affiliation{  Institute-Lorentz for Theoretical Physics, Leiden University, PO Box 9506, 2300 Leiden, The Netherlands}

\date{\today}

\begin{abstract}
Weak single-ion anisotropy can stabilize a finite-temperature transition in a two-dimensional Heisenberg ferromagnet even when the anisotropy energy is orders of magnitude smaller than the exchange energy. We use Monte Carlo simulations to map the phase diagram of the classical square-lattice model for both easy-axis and easy-plane anisotropy and combine with analytical estimates that we derive. Binder cumulants and susceptibility scaling identify an easy-axis Ising transition for all studied $D<0$, while helicity-modulus measurements and algebraically decaying spin correlations support an easy-plane Berezinskii–Kosterlitz–Thouless transition for all studied $D>0$. Down to $|D|/J=10^{-3}$, both transition temperatures remain a substantial fraction of the exchange scale, consistent with inverse-logarithmic suppression. Near the isotropic point, on both sides, a broad specific-heat maximum remains near $k_BT/J\simeq 2/3$, which can even obscure the Ising peak.
\end{abstract}

\maketitle

%\section{\label{sec:intro}Introduction}

The observation of ferromagnetism in monolayer CrI$_3$, CrPS$_4$, and few-layer Cr$_2$Ge$_2$Te$_6$ has renewed interest in two-dimensional magnetism and its potential applications in van der Waals materials \cite{huang2017layer,Son2021Oct,gong2017discovery,gibertini2019magnetics}. A central question is how magnetic \textit{single-spin} anisotropy stabilizes finite-temperature order when its energy scale is much smaller than the exchange interaction. Understanding this separation of scales requires a careful treatment of thermal fluctuations, which become particularly important near the isotropic limit. 

In two dimensions, short-range isotropic Heisenberg interactions cannot sustain spontaneous long-range magnetic order at nonzero temperature \cite{mermin1966absence,Beekman2026SSB}. An easy-axis anisotropy permits a transition of the Ising universality class into a state with long-range ferromagnetic order, whereas an easy-plane anisotropy supports a Berezinskii-Kosterlitz-Thouless (BKT) transition into a quasi-long-range ordered phase with algebraically decaying spin correlations \cite{kosterlitz1973ordering,nelson1977universal}. Renormalization-group (RG) treatments predict that both transition temperatures vanish logarithmically as the anisotropy approaches zero \cite{irkhin1998thermodynamics,irkhin1999kosterlitz}. 
Intuitively, this result follows from the fact that in pure Heisenberg limit the spin correlation length grows exponentially upon cooling. For a weak anisotropy of either kind, this growth allows the anisotropy to become relevant over large correlated regions, producing a transition temperature, much larger in energy than the anisotropy.

Similar behavior has been extensively investigated in exchange-anisotropic XXZ models using Monte Carlo simulations and self-consistent harmonic approximations (SCHA) \cite{cuccoli1995two,pires1996classical,gouvea1999low}. On the other hand, single-ion anisotropy has received comparatively less attention, particularly in systematic studies connecting both signs of the anisotropy through the nearly isotropic regime. The two mechanisms can yield the same universality classes but differ in their microscopic fluctuations and strong-anisotropy limits. Recent approaches provide useful estimates of critical temperatures over broad parameter ranges on the Ising side \cite{torelli2019calculating}. However, resolving the weak-anisotropy limit remains numerically demanding because of large crossover lengths and finite-size effects. Moreover, an empirical interpolation accurate at accessible anisotropies need not reproduce exactly the RG results and critical temperature scaling as a function of the anisotropy.

\begin{figure}[t]
    \centering
    \includegraphics[width=\linewidth]{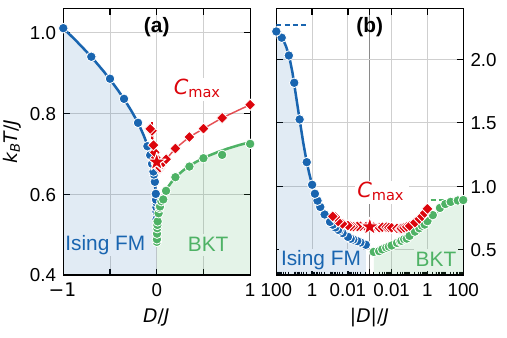}
    \caption{Phase diagram of the single-spin anisotropic Heisenberg model, Eq.~\eqref{eq:hamiltonian}, with a \textbf{a.} linear and \textbf{b.} logarithmic anisotropy scale. The blue shading represents an ordered Ising ferromagnetic phase, the green shading a algebraic long-range ordered BKT phase, and white is the paramagnetic phase. The red curve represents the temperature at the maximum of the specific heat curve. On the right plot, we visualize with dashed lines the ideal Ising and BKT limit. This phase diagram is computed using Monte Carlo simulations, described in detail in Sec.~\ref{Sec:MonteCarlo}.}
    \label{fig:pd1}
\end{figure}

Here, we resolve the finite-temperature phase diagram for extremely small single-spin anisotropies. This is obtained using a classical formulation of the spins, which allows us to focus on the role of thermal fluctuations in the system. This classical approach is also partially motivated by the relatively large $S=3/2$ moments of chromium in experimentally accessible two-dimensional materials \cite{huang2017layer,BedoyaPinto2021,Lado2017,Son2021Oct}. In particular, CrPS$_4$ bilayers have been demonstrated to have a tunable out-of-plane anisotropy, perhaps even switching sign \cite{Yao2025May}. Iron/nickel thiophosphates are also two-dimensional magnets with large moments and a recently experimentally observed tunable anisotropy and magnon gap through variation of the nickel content \cite{jana2023magnon,le2024tuning}. 

We determine the transition-temperature curves on both sides of the isotropic point, extending Monte Carlo calculations to very small anisotropies, using the results as a benchmark against analytical predictions found in literature and derived in this paper. The main phase diagram is summarized in Fig.~\ref{fig:pd1} and demonstrates the existence of low-temperature ordered phases, with transition temperatures on the exchange energy scale, for all studied finite anisotropies. Interestingly, even for extremely weak anisotropy $|D|/J = 10^{-3}$, the Ising and BKT transition temperatures remain at the order of the Heisenberg exchange $J$.

We compare mean-field and spin-wave estimates with a SCHA treatment of both easy-axis and easy-plane anisotropies and demonstrate their similarity to RG predictions. Susceptibilities, Binder cumulants, spin correlations, and the easy-plane helicity modulus, obtained from Monte Carlo simulations, provide complementary transition diagnostics. We also distinguish the transition from the broad specific-heat maximum associated with short-range correlations, which approaches the Heisenberg maximum at a nonzero temperature as $D\to0$. Finite-size effects are examined, including the simultaneous appearance of this maximum and an Ising critical anomaly, making the specific heat peak ultimately a bad tool for diagnostics near the isotropic limit, as depicted in Fig.~\ref{fig:pd1}. Finally, correlation functions distinguish the low-temperature quasi-long-range order at weak easy-plane anisotropy from the finite correlation length of the isotropic model.

The lay-out of this paper is as follows. In Sec.~\ref{sec:model}, we introduce the model, give definitions of observables and recap some distinctive properties in the three known limits -- Ising, XY and isotropic. In Sec.~\ref{sec:analytics}, we present various calculations, originating from an analytic treatment of the Hamiltonian, which provide useful estimates for the system properties. In Sec.~\ref{Sec:MonteCarlo}, we describe our approach to Monte Carlo simulations on this system and present all numerical results. Finally, in Sec.~\ref{Sec:ResultsComparison} we compare the analytical and numerical results and make conclusions about their accuracy and relation to experiment.

\section{Single-Spin Anisotropic Heisenberg Model}
\label{sec:model}

\begin{figure}
    \centering
    \includegraphics[width=\linewidth]{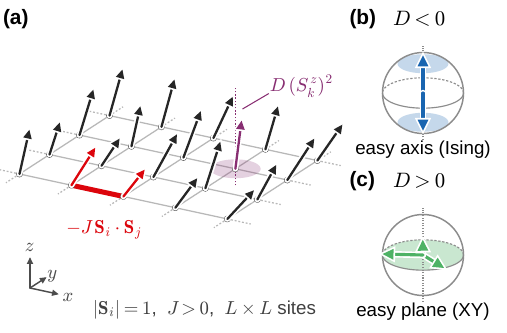}
    \caption{In this paper, we study the classical ferromagnetic Heisenberg model with single-spin anisotropy on the square lattice, given by Eq.~\eqref{eq:hamiltonian}. Here, we visualize the model: panel \textbf{a} shows the square lattice and the two terms of the Hamiltonian. The spins are classical, meaning they treated as unit vectors. When the anisotropy is negative, $D<0$, the spins prefer to point out of plane, this is the easy axis or Ising limit (\textbf{b}). When $D>0$, spins prefer to stay in-plane, which is the easy plane or XY limit (\textbf{c}). }
    \label{fig:HeisenbergModel}
\end{figure}

We consider classical spins, ${\bm S}_i\in S^2$, on a two-dimensional square lattice with ferromagnetic nearest-neighbor exchange and uniaxial single-ion anisotropy,
\begin{align}
    H = -J \sum_{\langle ij \rangle} {\bm S}_{i}\cdot{\bm S}_{j}
        + D\sum_i (S_i^z)^2 \,,
    \label{eq:hamiltonian}
\end{align}
where $J>0$ and each nearest-neighbor bond is counted once. Positive $D$ favors in-plane spins, while negative $D$ favors alignment along the $z$-axis. The model interpolates between the Ising limit, $D/J\to-\infty$, the isotropic Heisenberg model at $D=0$, and the planar XY rotor limit, $D/J\to+\infty$. The full model is visualized in Fig.~\ref{fig:HeisenbergModel}.

For finite anisotropy, the spins retain all three components, but their critical behavior is governed by the symmetry.
The total symmetry group of the model for $D \neq 0$ is $O(2) \times\mathbb{Z}_2$, which generalizes to a full $O(3)$ symmetry for $D=0$ (the Heisenberg point). 

For $D<0$, the system at low temperatures is expected to form Ising ferromagnetic order along the easy axis. In the ordered phase the discrete $\mathbb{Z}_2$ symmetry is spontaneously broken. Due to its discrete nature, this symmetry breaking persists up to a finite temperature second-order critical point. 

For $D>0$, however, the Mermin-Wagner theorem\cite{mermin1966absence,Beekman2026SSB} prevents any symmetry breaking of $U(1)$ symmetry at any finite temperature. While conventional long-range order cannot exist, the easy-plane degrees of freedom can host algebraic long-range order with a finite temperature BKT transition. 

While nonuniversal behavior can renormalize the energy scales for any finite $D/J$, it is expected that this symmetry analysis persists to all nonzero $D$. The corresponding expectations are, therefore, an Ising transition and a BKT transition, for $D<0$ and $D>0$, respectively. Within this model, varying the anisotropy does not by itself provide a mechanism for an additional universality class. This expectation is not a symmetry-based proof, however, and this motivates us to study the model, particularly near the isotropic point. Moreover, we want to quantify the renormalization of $T_c$ and $T_{\rm BKT}$ for arbitrarily small anisotropies. 

Before delving into analytical estimates for the anisotropic Heisenberg model, we will now briefly discuss the known critical behaviors of the Ising, XY and Heisenberg regime.

We will express the critical behavior in terms of the magnetic susceptibility
\begin{align}
    \chi = \frac{N}{k_BT} \left(
    \braket{|{\bm m}|^2} - \braket{|{\bm m}|}^2
    \right)
    \label{Eq:ChiDefinition}
\end{align}
where we have defined the magnetization as
\begin{align}
    {\bm m} = \frac{1}{N} \sum_{i} {\bm S}_i,
\end{align}
where $N = L^2$ is the number of sites and $T$ the temperature. We will also look at the $z$ and $xy$-components of the susceptibility,
\begin{align}
    \chi_z & = \frac{N}{k_BT} \left(
    \braket{m_z^2} - \braket{|m_z|}^2
    \right),
    \label{Eq:ChiZDefinition} \\
    \chi_{xy} & = \frac{N}{k_BT} \left(
    \braket{m_{xy}^2} - \braket{|m_{xy}|}^2
    \right),
    \label{Eq:ChiXYDefinition} 
\end{align}
where $m_{xy}^2 = m_x^2 + m_y^2$.

In addition, we will consider the specific heat,
\begin{align}
    C = \frac{1}{N k_BT^2} \left(
        \braket{H^2} - \braket{H}^2
    \right).
\end{align}

\subsection{Ising transition ($D<0$)}

In the limit $D/J\to-\infty$, the spins are restricted to ${\bm S}_i=\pm\hat{\bm z}$ and Eq.~\eqref{eq:hamiltonian} reduces to the square-lattice Ising Hamiltonian. Its critical temperature is $k_BT_{\rm I}/J=2/\ln(1+\sqrt{2})$ \cite{onsager1944crystal}. For finite $D<0$, transverse fluctuations shift the transition temperature, while the transition is expected to retain two-dimensional Ising critical behavior.

Below the Ising critical temperature $T_{\rm I}(D)$, the system spontaneously breaks the $\mathbb{Z}_2$ symmetry and develops a nonzero out-of-plane magnetization. Writing the reduced temperature as $t=\frac{T-T_{\rm I}(D)}{T_{\rm I}(D)}$, the relevant critical scalings near the transition are
\begin{align}
    m_z \propto (-t)^{1/8},\; \xi \propto |t|^{-1}, \; \chi_z \propto |t|^{-7/4}, \; c &\propto -\ln|t| ,
\end{align}
where $m_z$ is the order parameter, $\xi$ is the correlation length, $\chi_z$ is the longitudinal susceptibility, and $c$ is the specific heat per spin \cite{onsager1944crystal,barouch1973zero}. Thus, the specific heat has a logarithmic divergence with a smooth peak, whereas the susceptibility diverges algebraically, showcasing a sharp peak. On finite lattices of linear size $L$, these singularities are rounded and since the correlation length is diverging and goes as $L$, we can write that in the critical region, the susceptibility maximum scales as $L^{7/4}$, while the specific-heat maximum
grows to first order as $\ln L$. We use these scalings as a diagnostic test for Ising criticality.

\subsection{BKT transition ($D>0$)}

In the limit $D/J\to+\infty$, the spins are confined to the easy plane and can be written as ${\bm S}_i=S(\cos\varphi_i,\sin\varphi_i,0)$. The Hamiltonian then becomes the XY rotor model, $H=-JS^2\sum_{\langle ij\rangle}\cos(\varphi_i-\varphi_j)$, which hosts a BKT quasi-long-range ordered phase at low temperatures, below $k_BT/J \approx 0.89$, characterized by bound vortex-antivortex pairs \cite{kosterlitz1973ordering}. A BKT transition separates it from a high-temperature disordered phase with unbound vortices and paramagnetism. For finite $D>0$, out-of-plane fluctuations renormalize the effective stiffness and vortex-core energy, as will be shown explicitly later, but the long-wavelength behavior is expected to remain of BKT type.

There is no spontaneous in-plane magnetization at finite temperature in the thermodynamic limit. Instead, below the transition there is algebraic spin correlation decay
\begin{align}
    \langle S^x_i S^x_j+S^y_i S^y_j\rangle
    \propto r_{ij}^{-\eta(T)}\,,
\end{align}
with $\eta(T_{\rm BKT})=1/4$. Above the transition, in the paramagnetic phase, there is another important signature of the BKT phase -- correlations decay exponentially and the correlation length diverges upon approaching $T_{\rm BKT}$ as
\begin{align}\label{eq:xi_T_XY}
    \xi\propto e^{b/\sqrt{T/T_{\rm BKT}-1}}\,,
\end{align}
where $b$ is a nonuniversal constant. This divergence of the correlation length near criticality is much stronger than the usual power-law divergence $\xi\sim t^{-\nu}$ of conventional second-order transitions like the Ising transition and there is no finite correlation length -- in the thermodynamic limit, one may regard $\xi$ as infinite throughout the BKT phase. An immediate consequence in finite-sized systems is that the transition temperature scales as $|T_{\rm BKT}(L)-T_{\rm BKT}(\infty)|\propto 1/\ln^2L$.

The renormalized and temperature-dependent spin stiffness $\rho$, defined as the coefficient of $(\nabla\varphi)^2/2$ in the large-distance free energy, at the transition temperature obeys the universal jump condition \cite{nelson1977universal}
\begin{align}\label{eq:universal_jump}
    \rho(T_{\rm BKT}^-)=\frac{2}{\pi} k_B T_{\rm BKT} \,.
\end{align}
Above the transition, the stiffness vanishes. Finite-size estimates approach this jump with logarithmic corrections. In finite systems, the in-plane susceptibility scales as $\chi_{xy}\propto L^{2-\eta(T)}$ in the BKT phase. Hence, at the transition, we can write 
\begin{align}
    \chi_{xy}(T_{\mathrm{BKT}},L)\propto L^{7/4}\,\ln^{1/8}(L/L_0),
    \label{eq:bkt_chi}
\end{align}
where we have included here also logarithmic corrections where $L_0$ is non-universal. Unlike the Ising case, the specific heat remains finite. Additionally, the maximum of its broad peak need not coincide with $T_{\mathrm{BKT}}$. Consequently, scaling of the specific heat is not a good diagnostic for identifying the BKT transition and phase but the susceptibility is. However, to further distinguish it from an Ising transition, one must also look into the spin correlations.

\subsection{Heisenberg point ($D=0$)}

At $D=0$, the Hamiltonian has full $O(3)$ symmetry and the Mermin-Wagner theorem excludes spontaneous magnetic ordering at finite temperature \cite{mermin1966absence}. However, it does not by itself exclude quasi-long-range order, as in the XY model. Instead a finite correlation length is predicted at low temperatures \cite{brezin1976spontaneous}
\begin{align}
    \ln\xi\sim\frac{2\pi J}{k_BT} + \dots
\end{align}

A possible finite-temperature BKT-like transition has been debated at large-enough system sizes. Recently, a large-scale Monte Carlo study showed that at low but finite temperatures, the correlation length grows exponentially with the inverse temperature but no transition was found \cite{yao2025asymptotic}.

The isotropic point thus separates the easy-axis and easy-plane regimes and for weak anisotropy, an extended regime of approximately Heisenberg behavior could accompany the asymptotic Ising or BKT regime. In the rest of this paper, we look at this regime and look into whether ordered phases persist at $|D|>0$.

\section{Analytical estimates}
\label{sec:analytics}

The model described by the Hamiltonian in Eq.~\eqref{eq:hamiltonian} has no known exact general solution at finite anisotropy. In this section, we present various approximate analytical methods, which help us better understand the role of thermal fluctuations at small anisotropy and provide a basis of comparison for numerical results.

\subsection{Ising side: Mean-field}

On the Ising side, the simplest approach is to assume an ordered state with $\left\langle {\bm S} \right\rangle=m\hat{\bm z}$ and consider a mean-field decoupling. The single-spin free energy can be expanded and written as 
\begin{align}
    f = & J\left(2-\frac{4J}{D}+\frac{8J e^{-D/k_BT}}{\sqrt{\pi D k_BT}\, {\rm erf}(\sqrt{D/k_BT})}\right) m^2 \nonumber \\
    &+{\rm const}+\mathcal{O}(m^4)
\end{align}
where ${\rm erf}(z)=\frac{2}{\sqrt{\pi}}\int_0^z e^{-t^2} dt$ is the error function. We verify that for $D<0$ the $m^4$ term is always positive and, therefore, the critical regime where the finite $m$ solution disappears is the point at which the quadratic term flips sign. This can be solved numerically and the result is summarized in Fig. \ref{Fig:AnalyticIsing}a. For $|D/J|\ll 1$, we can write an approximate expression for the critical temperature
\begin{align}\label{eq:Tc_MF}
    \frac{k_BT_c}{J} \approx \frac{4}{3} + \frac{4}{15}\frac{|D|}{J} - \frac{6}{175}\frac{|D|^2}{J^2} + \mathcal{O}\left(\frac{|D|^3}{J^3}\right)\,,
\end{align}
which famously and incorrectly predicts finite temperature order for $D=0$.

\subsection{Ising side: Spin-waves}

\begin{figure*}
    \centering
    \includegraphics[width=\linewidth]{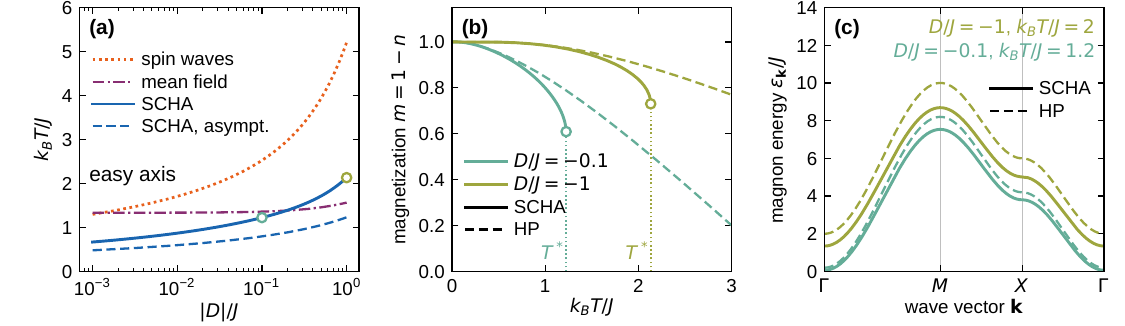}
    \caption{\textbf{a.} Comparison of different critical temperatures on the Ising side, obtained through different analytic estimates, as functions of the easy-axis single-ion-anisotropy $D$. Concretely, the orange dotted curve is obtained from Eq.~\eqref{eq:Tc_SW}, the purple dot-dashed from Eq.~\eqref{eq:Tc_MF}, the dashed blue from Eq.~\eqref{eq:Tc_SCHA_est}, and the solid blue from numerically solving the self-consistent Eq.~\eqref{eq:self_consistent}. \textbf{b.} Out-of-plane magnetization ($S=1$) as a function of temperature from non-interacting spin-waves (dashed lines) and from SCHA (solid lines). \textbf{c.} Magnon dispersion for different temperatures and anisotropies (dashed lines) and the effective dispersion with corrections from SCHA (solid lines).}
    \label{Fig:AnalyticIsing}
\end{figure*}

The mean-field approach describes fluctuations of a single spin in a uniform field. This gives a reasonable estimate towards the Ising limit. At weak anisotropy, however, long-wavelength fluctuations can reduce the magnetization even when neighboring spins remain nearly aligned. To account for these collective modes, we expand around the ferromagnetic state aligned along $\hat{\bm z}$ by performing a Holstein-Primakoff transformation, promoting the classical spins to operators and expressing them as 
\begin{align}
    S^z_i &= S - a_i^\dagger a_i  \\
    S^+_i &= S^x_i + iS^y_i = \sqrt{2S}\sqrt{1-\frac{a_i^\dagger a_i}{2S}} \;a_i \\
    S^-_i &= \left(S^+_i\right)^\dagger = a_i^\dagger \;\sqrt{2S}\sqrt{1-\frac{a_i^\dagger a_i}{2S}}\,.
\end{align}
Here, $a_i^\dagger$ and $a_i$ are magnon creation and annihilation operators, respectively. The spins and the $E_{\rm cl.}=-N(2J+|D|)S^2$ ground state, around which we expand, are classical, but magnons have an inherent bosonic character, making the following a semi-classical theory. Expanding for large $S$ and retaining quadratic and quartic terms gives
\begin{align}
    &H \approx H^{(2)} + H^{(4)} \,.
    \label{eq:magnon_hamiltonian_general}
\end{align}
Introducing the Fourier conjugate operator $a_{\bm k}=N^{-1/2}\sum_j e^{-i\bm k\cdot\bm r_j}a_j$, at leading order in $S$ the quadratic Hamiltonian becomes
\begin{align}\label{eq:scha_quadratic_hamiltonian}
    H^{(2)} = \sum_{\bm k} \varepsilon_{\bm k}^{(0)} a_{\bm k}^\dagger a_{\bm k},\; \varepsilon_{\bm k}^{(0)} = 4JS(1-\gamma_{\bm k}) + 2|D|S
\end{align}
where $\gamma_{\bm k} = \tfrac{1}{2}\left( \cos k_x + \cos k_y \right)$ gives the dispersion due to the lattice geometry and $2|D|S$ is the magnon gap. A very rough estimate for the critical temperature is the point where the average magnetization goes to zero due to the presence of magnons. The magnetization per site is $m=S-\left\langle a^\dagger a \right\rangle \approx S - \int \tfrac{d^2k}{4\pi^2} \frac{k_BT}{\varepsilon_{\bm k}^{(0)}}$ and, therefore, the critical temperature is
\begin{align}\label{eq:Tc_SW}
    k_BT_c^{\rm SW} \approx S\left(\smallint \tfrac{d^2k}{4\pi^2} \tfrac{1}{\varepsilon_{\bm k}^{(0)}} \right)^{-1} \,,
\end{align}
presented in Fig.~\ref{Fig:AnalyticIsing}a. This estimate is very inaccurate for two reasons. The spin wave theory assumes small deviations around the ordered phase, which is not the case near $T_c$. Furthermore, for large $|D|/J$, the spin-waves around the $\hat{z}$-aligned state are suppressed heavily and predict $k_BT_c^{\rm SW}\propto |D|$. This is inaccurate because in an Ising-like system the relevant order-destroying excitations are domains and domain walls, whereas magnons are delocalized spin fluctuations.

\subsection{Ising side: Self-Consistent Harmonic Approximation}

A more accurate description near $T_c$ should also treat magnon-magnon interactions. The SCHA allows rewriting a non-quadratic Hamiltonian $H$ as an approximate variational quadratic Hamiltonian $H_0$ with temperature-dependent constants. Assuming $H$ has the same configuration space as $H_0$, the variational free energy
\begin{align}\label{eq:free_energy_scha}
    F_{\rm var} = F_0 + \left\langle H-H_0 \right\rangle_0 = \left\langle H\right\rangle_0 -TS_0 \geq F
\end{align}
is minimized by varying the constants of $H_0$. This allows us to look for an estimate of the critical temperature $T_c$. We do so by looking at the temperature where a stable free-energy-minimizing self-consistent solution, smoothly connected to the $T=0$ solution, disappears.

The quartic term in Eq.~\eqref{eq:magnon_hamiltonian_general} is given by 
\begin{align}
    H^{(4)} =  &-|D|\sum_i a_i^\dagger a_i a_i^\dagger a_i - J\sum_{\langle ij \rangle} a_i^\dagger a_i a_j^\dagger a_j \nonumber \\ &+ \frac{J}{4}\sum_{\langle ij \rangle} \left( a_i^\dagger a_i + a_j^\dagger a_j \right)\left( a_i^\dagger a_j + a_j^\dagger a_i \right)\,.
\end{align}
We select a quadratic trial Hamiltonian, given by 
\begin{align}
    H_0 = \sum_{\bm k} \varepsilon_{\bm k} \; a_{\bm k}^\dagger a_{\bm k}\,,
\end{align}
where $\varepsilon_{\bm k}=\varepsilon_{\bm k}(T)$ is unknown. We introduce two quantities, functionals of $\varepsilon_{\bm k}(T)$ -- the average magnon site occupation and the average hopping term, given by
\begin{align}\label{eq:average_n}
    n &= \left\langle a_i^\dagger a_i\right\rangle_0 = \frac{1}{N}\sum_{\bm k} \left\langle a_{\bm k}^\dagger a_{\bm k}\right\rangle_0 = \frac{1}{N}\sum_{\bm k} n_{\bm k}  \\
    c &= \left\langle a_i^\dagger a_j\right\rangle_0 =\frac{1}{N}\sum_{\bm k} n_{\bm k} \gamma_{\bm k}\,, \label{eq:average_c}
\end{align}
respectively, where $i\neq j$ are always neighboring indices. Here, $n_{\bm k } = \frac{1}{e^{\varepsilon_{\bm k}/k_BT}-1}$ is the Bose-Einstein distribution. Therefore, making use of Wick's theorem for the fourth-order averages, we can write
\begin{align}
    &\langle H^{(2)}\rangle_0 /N = S[(2|D|+4J)n-4Jc] \\
    &\langle H^{(4)}\rangle_0 /N = -2J(n-c)^2 - 2|D|n^2 \,.
\end{align}
The Gaussian entropy of the system is
\begin{align}
    S_0 = k_B \sum_{\bm k} \left[ (1+n_{\bm k})\ln (1+n_{\bm k}) - n_{\bm k}\ln n_{\bm k}\right]\,.
\end{align}
and we minimize Eq.~\eqref{eq:free_energy_scha} with respect to $n_{\bm k}$, which is bijective to $\varepsilon_{\bm k}$, to obtain
\begin{align}\label{eq:self_consistent}
    \varepsilon_{\bm k} &= 2|D|(S-2n) + 4J(S+c-n)(1-\gamma_{\bm k}) \\ 
    &= \varepsilon_{\bm k}^{(0)} - 4|D|n + 4J(c-n)(1-\gamma_{\bm k}) \,.
\end{align}
This is a self-consistent equation, because both $n$ and $c$ are integral functionals of the dispersion $\varepsilon_{\bm k}$. It follows immediately that the gap magnitude is lowered and even more so at higher temperatures, as depicted in Fig.~\ref{Fig:AnalyticIsing}c. Hence, we conclude that magnon interactions further enable fluctuations and lower $T_c$.

We solve the self-consistent Eq.~\eqref{eq:self_consistent} iteratively by starting with $n$ and $c$ at $T=0$ and numerically updating them with each step. For a given $D/J$, we call $T^*$ the lowest temperature at which the iterative process does not converge. Hence, $T^*$ is not $T_c$ per se but it is nonetheless related to the disappearance of a local minimum of the variational free energy. We note that $n>\frac{S}{2}$ is unphysical due to a negative magnon gap, which limits the magnetization $m\geq\frac{S}{2}$ within SCHA. This introduces a jump in the magnetization but does not imply a first-order transition. All results are summarized in Fig.~\ref{Fig:AnalyticIsing}. Similarly to the spin wave analysis, at large $|D|/J$, this calculation misses the main magnetic-order-destroying effects and gives increasingly inaccurate results. Nevertheless, the SCHA captures the feedback of thermal fluctuations on the magnon spectrum and that increasing magnon occupation softens the excitation energies, thereby enhancing fluctuations and reducing the characteristic temperature.

\subsection{Ising side asymptotic behavior}

We expand the Bose-Einstein distribution in first order of $\varepsilon/k_BT$ and write Eq.~\eqref{eq:average_n} as 
\begin{align}
    n &\approx \frac{k_BT}{4\pi^2}\int_{\rm BZ} \frac{d^2k}{\Delta + \eta\,(2-\cos k_x - \cos k_y)} \nonumber \\
    &= \frac{2k_BT}{\pi(\Delta + 2\eta)} \,K\left( \frac{4\eta^2}{(\Delta+2\eta)^2} \right) \nonumber\\
    &\xrightarrow{d\to0^+} \frac{k_BT}{2\pi\eta} \,\ln\left( \frac{16\eta}{\Delta} \right)
\end{align}
where $\eta = 2J(S+c-n)$ is the bandwidth, $\Delta=2|D|(S-2n)$ is the magnon gap, and $K(x)$ is the elliptic-K function. Similarly, with the same assumptions, Eq.~\eqref{eq:average_c} is written as 
\begin{align}
    c = n-\frac{k_BT}{2\eta}\,.
\end{align}
Since both $n$ and $c$ tend to $\frac{S}{2}$ near the critical temperature, we can write $\delta n = \frac{S}{2}-n$ and $\delta c = \frac{S}{2}-c$ and keeping lowest order terms we obtain
\begin{align}
    &\delta c \approx \delta n + \frac{k_B T}{4 JS} \\
    &\delta n \approx \frac{S}{2} - \frac{k_BT}{4\pi JS} \ln \left( \frac{8J}{|D|\,\delta n} \right) \label{eq:delta_n}
\end{align}

Eq.~\eqref{eq:delta_n} has a solution with $\delta n \geq 0$ if $|D|\,\delta n \geq 8 J e^{-2\pi JS^2/k_BT}$. This defines a maximal temperature, at which the SCHA equations can be solved. To find it, we consider
\begin{align}
    f(\delta n,T)=\delta n - \frac{S}{2} + \frac{k_BT}{4\pi JS}\ln\left( \frac{8J}{|D|\,\delta n} \right)
\end{align}
which is convex and, therefore, we require at the temperature endpoint, where $f$ intersects the abscissa at its minimum, that $f(\delta n^*,T^*)=\partial_{\delta n}f(\delta n^*,T^*)=0$. Therefore,
\begin{align}
    k_BT^*=\frac{-2\pi JS^2}{W_{-1}\left(\frac{-|D|}{16 e J}\right)}
\end{align}
where $W_{-1}(x)$ is the Lambert-W function. Small $|D|/J$ gives the approximate critical temperature 
\begin{align}\label{eq:Tc_SCHA_est}
    k_BT^*\approx \frac{2\pi JS^2}{1+\ln \frac{16J}{|D|} +\ln\ln \frac{16 eJ}{|D|}+\mathcal{O}(1)}\,.
\end{align}

\subsection{Ising side: Renormalization Group}

For weak easy-axis single-ion anisotropy, RG describes how thermal fluctuations on successively longer length scales renormalize the spin stiffness and anisotropy. In a perturbative RG calculation, a loop represents an independent integration over an internal fluctuation momentum. The one-loop calculation gives the first fluctuation correction to the flow and captures the leading inverse-logarithmic dependence of the critical temperature on $|D|/J$. Including two-loop improves the result near the isotropic regime. Since even a weak anisotropy can become increasingly important at large length scales, renormalization of the anisotropy eventually suppresses fluctuations to the point where the only remaining degree of freedom is the sign of the magnetization. Matching to the Ising model gives
\begin{align}\label{eq:Tc_RG}
    k_BT_c = \frac{4\pi \rho_s}{\ln\frac{J}{|D|} + 4 \ln\ln\frac{J}{|D|} + C_1 + \mathcal{O}(1)}
\end{align}
where $\rho_s$ is the zero-temperature isotropic spin stiffness and $C_1$ is a constant \cite{irkhin1998thermodynamics}. This result has the same form as the result of the SCHA, presented in Eq.~\eqref{eq:Tc_SCHA_est}.

\subsection{Self-consistent harmonic approximation on the XY side}

\begin{figure*}
    \centering
    \includegraphics[width=\linewidth]{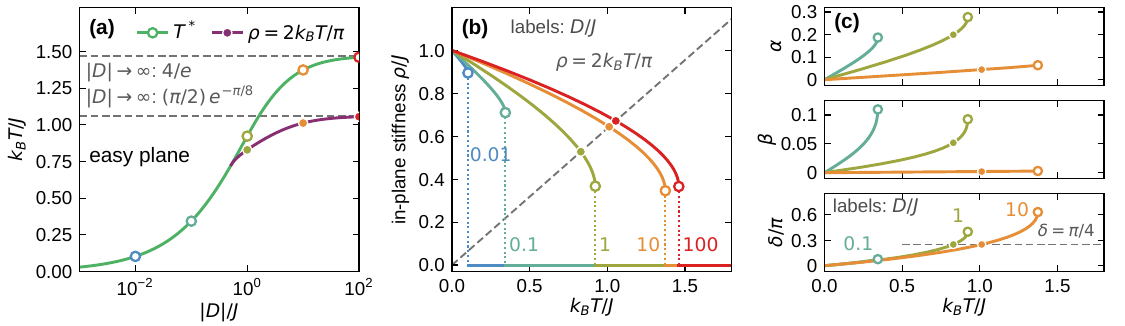}
    \caption{\textbf{a.} Temperature $T^*$, where the nontrivial SCHA solution disappears, as a function of the anisotropy for $D>0$. The known pure XY model SCHA result is marked by a grey dashed line. In purple is given an estimate for $T_{\rm BKT}$, obtained from the temperature, at which the SCHA spin stiffness obeys the universal jump condition from Eq.~\eqref{eq:universal_jump}. \textbf{b.} Spin stiffness for different values of $D$ and critical temperature, beyond which no non-trivial self-consistent solution exists as a function of $D$. \textbf{c.} Plots of the mean-square on-site $z$-component of the spins, average $z$-alignment of neighboring spins, and the mean-square in-plane angle between neighboring spins, as functions of temperature.}
    \label{Fig:AnalyticXY}
\end{figure*}

We perform a similar SCHA calculation for $D>0$, starting from a classical Villain expansion \cite{villain1975theory}
\begin{align}
    S^+_i = e^{i\varphi_i}\,\sqrt{S^2-\left( S^z_i \right)^2}\,,\quad S^-=\left( S^+ \right)^*
\end{align}
where $\varphi_i$ is the in-plane rotation angle at site $i$. For simplicity, we write the $z$-component of the spin on site $i$ as $z_i$. Here, unlike for magnons on the Ising side, the Hamiltonian is a function of classical variables and is given by
\begin{align}
    H = & -J\sum_{\langle ij\rangle} \left( z_iz_j + \sqrt{S^2-z_i^2} \sqrt{S^2-z_j^2}\,\cos\left(\varphi_i-\varphi_j\right) \right) \nonumber \\
    & + D \sum_i z_i^2\,.
\end{align}
We consider a quadratic trial Hamiltonian 
\begin{align}
    H_0 = \sum_{{\bm q} } a_{\bm q}\, \varphi_{\bm q}\varphi_{-\bm q} + b_{\bm q}\, z_{\bm q}z_{-\bm q}\,.
\end{align}
and minimize the variational free energy with respect to $a_{\bm q}$ and $b_{\bm q}$. Averaging over the square roots, in general, requires additional numerical methods for distributions sampling to evaluate the observables. Instead, expanding in $z/S<1$,
\begin{align}
    &\sqrt{S^2-z_i^2} \sqrt{S^2-z_j^2} = \\
    &=S^2 -\frac{z_i^2}{2} -\frac{z_j^2}{2} + \frac{z_i^2z_j^2}{4 S^2} - \frac{z_i^4}{8S^2} - \frac{z_j^4}{8S^2} + \mathcal{O}(z^6)     \nonumber \,.
\end{align}

We consider the quantities
\begin{align}
    \alpha &= \left\langle z_i^2\right\rangle_0 = \frac{k_BT}{2N}\sum_{\bm q}\frac{1}{b_{\bm q}} \\
    \beta &= \left\langle z_iz_j\right\rangle_0 = \frac{k_BT}{2N}\sum_{\bm q}\frac{\gamma_{\bm q}}{b_{\bm q}}\\
    \delta &= \left\langle (\varphi_i-\varphi_j)^2\right\rangle_0 = \frac{k_BT}{N}\sum_{\bm q >0}\frac{1-\gamma_{\bm q}}{a_{\bm q}}\,,
\end{align}
in which the full Hamiltonian per site, averaged over the quadratic configurations with Gaussian distributions, is 
\begin{align}
    \frac{\left\langle H \right\rangle_0}{N} = -2J\beta - J\left( 2S^2-2\alpha+\tfrac{\beta^2-\alpha^2}{S^2} \right) e^{-\delta/2} + D \alpha\,.
\end{align}
The Gaussian entropy per site is, in turn, given by 
\begin{align}
    \frac{S_0}{N} = -\frac{k_B}{2N}\sum_{\bm q >0} \left(\ln a_{\bm q} + \ln b_{\bm q}\right) + {\rm const}\,.
\end{align}
so that minimizing the variation free energy gives the self-consistent equations
\begin{align}\label{eq:sc_aq}
    a_{\bm q} &= J\left( 2S^2-2\alpha + \frac{\beta^2-\alpha^2}{S^2} \right) \left( 1-\gamma_{\bm q} \right) e^{-\delta/2} \\
    b_{\bm q} &= |D| +  J\left( 2 + \frac{2\alpha}{S^2} \right)  e^{-\delta/2} - J\left( 2 + \frac{2\beta}{S^2} e^{-\delta/2} \right) \gamma_{\bm q} \,.\label{eq:sc_bq}
\end{align}
We define the in-plane spin stiffness through $E_{\varphi}=\frac{\rho}{2}\sum_{\langle ij \rangle} \left(\Delta\varphi_{ij}\right)^2$, which gives $a_{\bm q} = 2\rho (1-\gamma_{\bm q})$, and so
\begin{align}\label{eq:spin_stiffness_SCHA}
    \rho = J\left( S^2-\alpha + \frac{\beta^2-\alpha^2}{2S^2} \right) e^{-\delta/2}\,,
\end{align}
reproducing the $D\gg1$ limit $\rho_{XY}=JS^2e^{-k_BT/4\rho}$ \cite{pires1996calculation} and the zero temperature limit $\rho_{0}=JS^2$.

We solve Eq.~\eqref{eq:sc_aq} and Eq.~\eqref{eq:sc_bq} iteratively, similarly to the Ising side, starting from $a_{\bm q}^{(0)}=2JS^2(1-\gamma_{\bm q})$ and $b_{\bm q}^{(0)}=D+2J-2J\gamma_{\bm q}$. The results are presented in Fig.~\ref{Fig:AnalyticXY}, considering $S=1$. We observe that the larger $D/J$ is, the fewer out-of-plane fluctuations there are. Conversely, at smaller $D/J$, the effective in-plane spin component is lowered, producing spin stiffness that decays faster with increasing temperature. This also results in lower spin stiffness at lower $D/J$, whereas at larger values the $D/J\to\infty$ limit is approached, where the critical temperature can be shown to be $k_BT^*/JS^2=4/e$, derived from a pure XY rotor model. Needless to say, this calculation ignores vortices completely, even though they are a key component of the transition. Hence, unlike for the Ising side at small anisotropy, the temperature endpoint of the SCHA solution on the XY side is not a good estimate for $T_{\rm BKT}$. However, we argue that the out-of-plane fluctuations play a meaningful role in lowering the spin stiffness and $T_{\rm BKT}$, as suggested by Irkhin and Katanin as well \cite{irkhin1999kosterlitz}. In the regions where $T_{\rm BKT}<T^*$, we can make a better estimate for $T_{\rm BKT}$ by applying the universal jump condition from Eq.~\eqref{eq:universal_jump}. The results are presented in Fig.~\ref{Fig:AnalyticXY}a and in Fig.~\ref{fig:MainFigure} we see that they are not far off the numerically obtained $T_{\rm BKT}$.

\subsection{XY side: Renormalization Group}

For easy-plane anisotropy, similar results appear as those from the Ising side RG. Namely, beyond a crossover scale, out-of-plane fluctuations are suppressed and the remaining in-plane angle is described by an effective XY rotor model. Renormalized spin stiffness, vortex fugacity and vortex creation probability are matched to a BKT transition to give a two-loop result, identical in form to the one on the Ising side from Eq.~\eqref{eq:Tc_RG} but with a different constant \cite{irkhin1999kosterlitz}.

\section{Monte Carlo simulations}
\label{Sec:MonteCarlo}

We are now in a position to obtain numerically exact properties of the critical behavior of the model for the whole range of anisotropies, both weak and strong, and both for Ising and XY limits. 
We do so by performing classical spin, large-scale Monte Carlo simulations, which allow us to find the transition temperature for the Ising and BKT transitions for $D<0$ and $D>0$, respectively.

These two limiting cases have fundamentally different characteristics, as was described in Sec.~\ref{sec:model}. This also means that we should use Monte Carlo updates that can capture both limits. For this, we will use a combination of different types of local Metropolis updates, cluster updates, and parallel tempering. 

Below, we will first describe the details of our Monte Carlo algorithm in Sec.~\ref{Sec:MonteCarloMethods}, followed by the results on the Ising (Sec.~\ref{Sec:ResultsIsing}) and XY side (Sec.~\ref{Sec:ResultsXY}). We conclude with a full comparison of both sides of the Heisenberg point in Sec.~\ref{Sec:ResultsComparison}. The results presented in this Section allow us to assess the accuracy of theoretical predictions, as well as to produce a phase diagram near the isotropic limit -- see Fig.~\ref{fig:MainFigure}.

\subsection{Methods}
\label{Sec:MonteCarloMethods}

\begin{figure*}
    \centering
    \includegraphics[width=\linewidth]{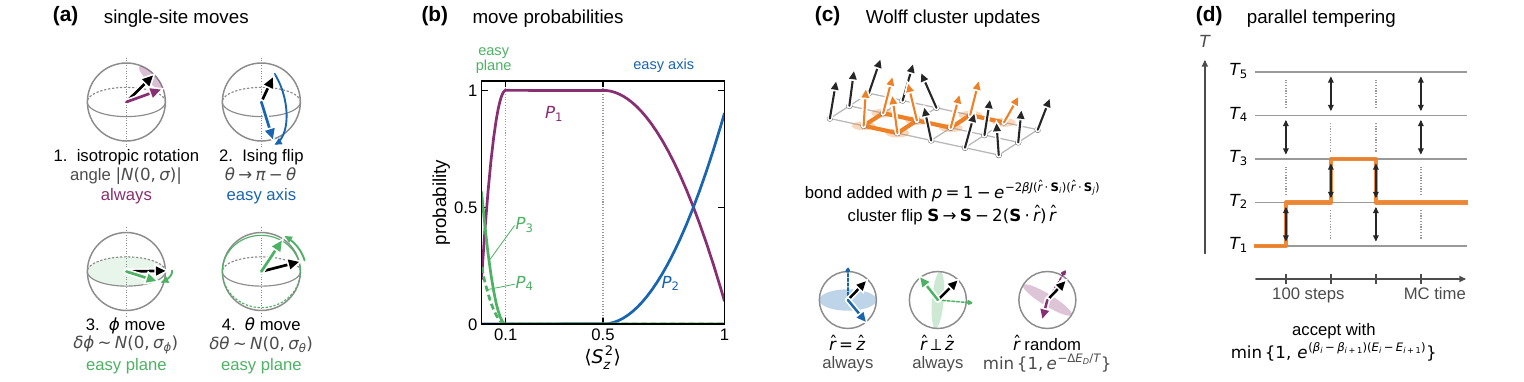}
    \caption{Our Monte Carlo algorithm combines three types of updates. \textbf{a.} For local updates we use the Metropolis algorithm, with four different types of proposed updates: an isotropic rotation, an Ising flip, and an update of either the $\phi$ or $\theta$ angle of the classical spin. 
    \textbf{b.} Which single-site update is chosen, depends on the measured $\braket{S_z^2}$: in the Ising limit, we focus on the flips, and in the XY limit, we focus on the $\phi, \theta$ moves.
    \textbf{c.} The cluster updates follow the generalized Wolff algorithm to construct the cluster, which is then flipped either always or with a probability depending on the change in anisotropy energy $\Delta E_D$. 
    \textbf{d.} After every 100 Monte Carlo steps, we use the parallel tempering method to propose a swap of configurations between neighboring temperatures.}
    \label{Fig:MonteCarloUpdates}
\end{figure*}

We simulated classical spins with unit length, on the $L\times L$ square lattice with periodic boundary conditions. 
Each Monte Carlo step consists of a single-spin update on every site, followed by $n_{\rm cl}$ cluster moves. Every 100 Monte Carlo sweeps, we propose a swap of configurations at neighboring temperatures using the parallel tempering approach. An overview of the Monte Carlo updates we use is shown in Fig.~\ref{Fig:MonteCarloUpdates}.

For each single-spin update (Fig.~\ref{Fig:MonteCarloUpdates}a), we choose among four trial moves with probabilities that depend on the instantaneous average out-of-plane alignment of the spins configuration, $\langle S_z^2 \rangle$. The proposed update is then accepted using the standard Metropolis algorithm.
Writing $\theta_i$ and $\phi_i$ for the polar and azimuthal angles of spin $i$, respectively, the four candidate single-spin updates are:
\begin{enumerate}
    \item \textit{Isotropic rotation.}
    We rotate the spin in a randomly chosen direction, tangent to its previous direction. The amplitude of the rotation is chosen from a Gaussian distribution, whose standard deviation is adjusted, and the angle change is capped at $\pi$. This move is the default available throughout the range of $\langle S_z^2\rangle$, and is the sole proposal when $0.1 <\langle S_z^2 \rangle < 0.5$. The isotropic update is proposed whenever the Ising and XY updates (see below) are not chosen. The total probability of choosing each type of update is shown in Fig.~\ref{Fig:MonteCarloUpdates}b.

    \item \textit{Ising flip.}
    When the system is in the Ising regime, we include the proposal where the polar angle $\theta_i$ is flipped to $\pi-\theta_i$ at fixed azimuth. This reverses $S_i^z$, while preserving the in-plane components. The probability for this move to be proposed grows with $\braket{S_z^2}$ so that in the easy-axis limit, it becomes an Ising flip. When $\braket{S_z^2}>\tfrac{1}{2}$, it is proposed with probability
    \begin{align}
        P_{\rm flip} &= 3.61 (\braket{S_z^2}-\tfrac{1}{2})^2
    \end{align}

    \item \textit{Azimuthal rotation.}
    When the system is near the XY limit, so that the spins mostly point in-plane, we include the proposal to rotate the azimuthal angle $\phi_i$, while keeping $\theta_0$ fixed. 
    This move samples rotations about the $\hat{\bm z}$ axis. Whenever $\braket{ S_z^2} < 0.1$, it is proposed with probability
    \begin{align}
        P_\varphi &= 0.7 P_{\rm XY}
    \end{align}
    where 
    \begin{align}
        P_{\rm XY} = (0.9 - 9 \braket{ S_z^2} )^2.
        \label{Eq:ProbabilityXYupdate}
    \end{align}

    \item \textit{Polar rotation.}
    In the same easy-plane limit, we include the update to change $\theta_i$ at fixed $\phi_i$. This move samples out-of-plane fluctuations while preserving the azimuthal direction of the spin. Whenever $\braket{ S_z^2} < 0.1$,  is proposed with probability
    \begin{align}
        P_\theta &= 0.3 P_{\rm XY}
    \end{align}
    where $P_{\rm XY}$ is given by Eq.~\eqref{Eq:ProbabilityXYupdate}. 
\end{enumerate}

The magnitude of the three rotations follow a Gaussian distribution, the variance of which is updated during thermalization sweeps, to obtain an average acceptance rate of $0.35$ for the isotropic rotation and $0.44$ for the two XY rotations.\cite{gelman1992inference,roberts2001optimal}

Fig.~\ref{Fig:MonteCarloUpdates}b shows the probability of selecting each single-site update. Once a type of update is selected, we accept it with probability
\begin{align}
    P = \min \left[
        1,e^{-\beta\Delta E} \mathcal{J} \right],
\end{align}
where $\beta = 1/k_BT$ is the inverse temperature, $\Delta E$ is the energy difference in the system if the spin update would occur, and $\mathcal J=\sin\theta_i'/\sin\theta_i$ for the polar rotation, whose Gaussian proposal is symmetric in $\theta$ rather than on the sphere, and $\mathcal J=1$ for the other three moves, whose proposals are symmetric with respect to the measure $d\Omega=\sin\theta\,d\theta\,d\phi$.
In our model, only site $i$ itself and its four nearest neighbors contribute to $\Delta E$.

To sample collective spin reversals, we supplement the single-spin updates with a Wolff single-cluster update \cite{wolff1989collective}, shown in Fig.~\ref{Fig:MonteCarloUpdates}c. The presence of an anisotropy forces us to modify the original algorithm for $O(3)$ spins. For a site $i$ in the cluster and a site $j$ outside of it, the original Wolff algorithm adds site $j$ to the cluster $\mathcal{C}$ with probability 
\begin{align}
    P_{{\bm r}}({\bm S}_i,{\bm S}_j)=1-\exp\!\left(\min\left[ 0,-2\beta J({\bm S}_i\cdot{\bm r})({\bm S}_j\cdot{\bm r}) \right]\right)
\end{align}
where $\hat{\bm r} \in S^2$ is a randomly chosen unit vector and each bond is tested at most once. Then, the projection of every spin in the cluster along $\bm r$ is flipped. When the cluster is flipped, this algorithm obeys detailed balance for the Heisenberg interaction. However, the single-spin anisotropy term breaks detailed balance by a factor $e^{\beta\Delta E_D}$ where
\begin{align}
    \Delta E_D = 4D\sum_{i\in \mathcal{C}}({\bm S}_i\cdot{\bm r})({\bm r}\cdot\hat{{\bm z}})\left[ ({\bm S}_i\cdot{\bm r})({\bm r}\cdot\hat{{\bm z}}) - S_i^z \right]
\end{align}
is the energy difference due to the anisotropy when flipping the cluster.
We restore detailed balance in the presence of single-spin anisotropy as follows.
First, we choose the ${\bm r}$-vector with 1/3 probability each either ${\bm r} = {\hat{\bm z}}$, ${\bm r} \perp { \hat{\bm z}}$, or a completely random direction. For ${\bm r} = {\hat{\bm z}}$ or ${\bm r} \perp { \hat{\bm z}}$, $\Delta E_D$ is zero and the cluster is always flipped.
If it is a random direction, we need to correct for the nonzero $\Delta E_D$ 
by adding an acceptance probability $P=\min \left[ 1,e^{-\beta\Delta E_D } \right]$ for the cluster to be flipped after it is constructed. 

After the single-site updates have been performed on every site, we perform $n_{\rm cl}$ cluster updates. The number $n_{\rm cl}$ is adjusted during the thermalization run such that $n_{\rm cl}$ times the average cluster size equals $L^2$. 

In addition to the single-spin and cluster updates, we use the technique of parallel tempering \cite{Hukushima1996Jun}. In this method, simulations are performed in parallel for many different temperatures. After each 100 Monte Carlo steps, we swap the spin configurations of neighboring temperatures with probability $\min \left[ 1, e^{(\beta_i - \beta_{i+1}) (E_i - E_{i+1})} \right]$, as shown in Fig.~\ref{Fig:MonteCarloUpdates}d. Here $E_i$ is the total energy of the configuration at inverse temperature $\beta_i$.

The temperature range, system sizes (up to $L=512$), and number of Monte Carlo steps (up to $10^6$) were adjusted throughout our range of parameters to optimize computational times. We focused on the critical regime, and we monitored convergence using the Gelman-Rubin statistic computed from segments of each chain, requiring $\hat R<1.005$ \cite{gelman1992inference}. 
Our main runs ($|D|/J\le0.05$ with $L=64$--$512$ on the easy-axis side and $L=64$--$384$ on the easy-plane side, and $2\le|D|/J\le100$ with $L\le256$) used the algorithm described above, with $6\times10^4$ Monte Carlo steps per temperature, the first $1.5\times10^4$ for thermalization, and a measurement every 10 steps. Error bars were obtained with a jackknife over 20 blocks. 
The specific heat and correlation length data ($L\le400$, $|D|/J\le1$) are obtained from runs with $10^6$ sweeps and binned error bars.

\subsection{Results: Ising side}
\label{Sec:ResultsIsing}

\begin{figure*}
    \centering
    \includegraphics[width=\linewidth]{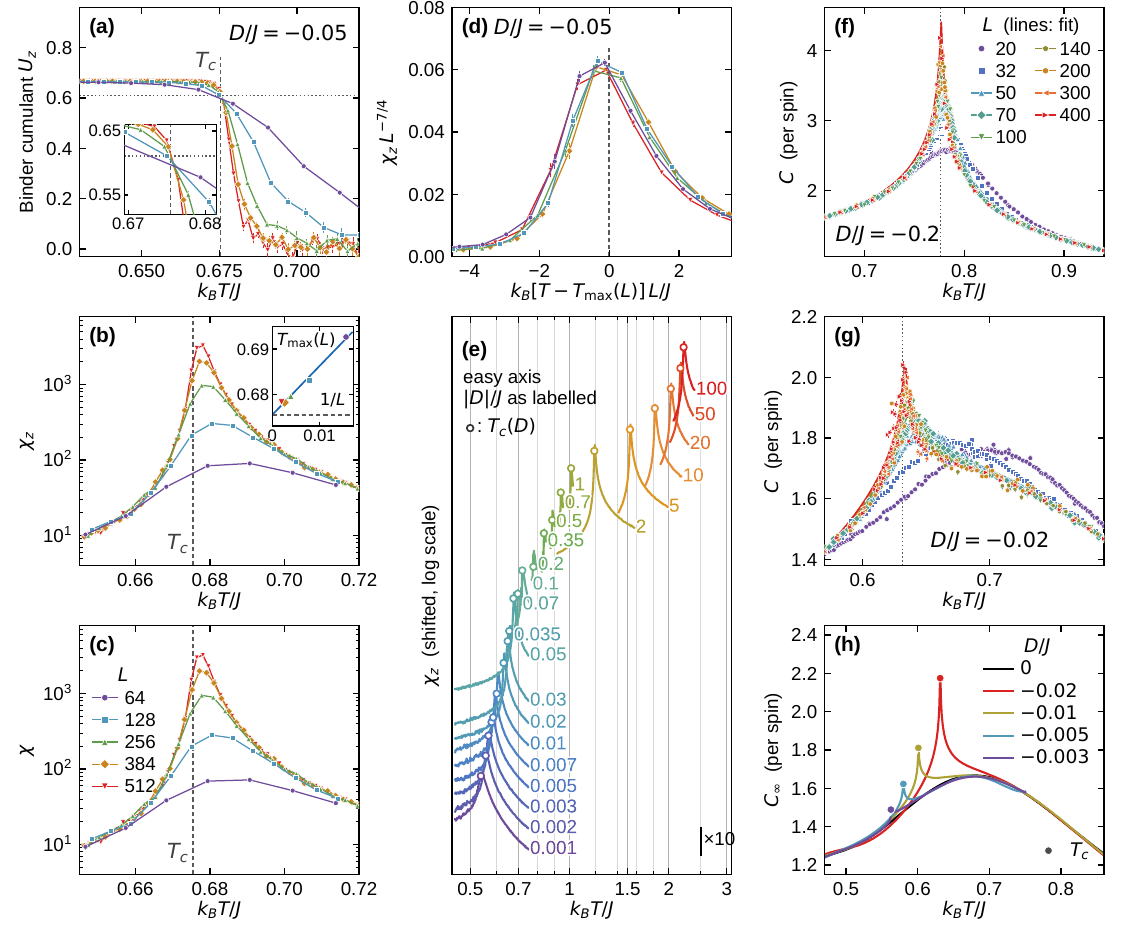}
    \caption{Monte Carlo results for Ising anisotropy ($D<0$). \textbf{a.} The Binder cumulant $U_z$, here shown for $D/J = -0.05$, is a very efficient way to find the precise transition temperature. The different colors refer to the system sizes up to $L=512$ as labeled in panel c. \textbf{b.} The $z$-component of the magnetic susceptibility $\chi_z$ diverges close to the transition, with the maximum approaching the Binder cumulant indication of $T_c$. 
    \textbf{c.} The total magnetic susceptibility also diverges. 
    \textbf{d.} All the $\chi_z$ curves collapse when $(T - T_{\rm max}(L))L$ is plotted against $\chi_z L^{-7/4}$, showing consistent scaling of the susceptibility with exponent $\nu=1$ and $\gamma = 7/4$. 
    \textbf{e.} The whole range of $|D|$ from $D/J=-0.001$ to $D/J = -100$ displays Ising criticality, as illustrated by the $\chi_z$ for the largest system size considered $(L=512)$. 
    \textbf{f.} For relatively large anisotropy, $D/J = -0.2$, the specific heat has a clear logarithmic divergence consistent with Ising criticality. Here we show data up to $L=400$, with a smooth line as fit through the Monte Carlo data points.
    \textbf{g.} For very small anisotropy, there are severe finite size effects in the specific heat. In addition to the logarithmic peak, a `bump' appears at $k_BT/J \simeq 2/3$ that is not associated with a phase transition. At small system sizes, the bump is the only discernible feature.
    \textbf{h.} A smooth fit of the specific heat, extrapolated to $L=\infty$ (see main text for details), shows that the size of the logarithmic peak becomes smaller than the $k_BT/J \simeq 2/3$ `bump' when the anisotropy becomes arbitrarily small.}
    \label{fig:IsingResults}
\end{figure*}

We are now in a position to present our results for the critical behavior of the model on the Ising side of the anisotropy. We expect there to exist a second order phase transition into a ferromagnetic phase for all $D<0$. The transition temperature can very accurately be computed using the Binder cumulant\cite{binder1981finite,kamieniarz1993universal}, defined as
\begin{align}
    U_z=1- \frac{\braket{m_z^4}}{3\braket{m_z^2}^2}.
\end{align}
In the thermodynamic limit, $U_z$ changes from $2/3$ in the ordered phase, to $U_z = 0$ in the disordered phase. The Binder cumulant curves for finite size $L$ all cross at the transition temperature with a universal value $U_c^* = 0.6107$ \cite{binder1981finite}. In Fig.~\ref{fig:IsingResults}a we show the Binder cumulant for $L=64$ to $512$ for $D/J=-0.05$, clearly showing the expected behavior from which we extract $T_c$. For all values of $D<0$ we indeed find such a crossing.

While the Binder cumulant is a numerically interesting way to find the critical temperature, the second order phase transition can also be found from physically relevant observables. First, consider the total magnetic susceptibility $\chi$, and the $z$-component susceptibility $\chi_z$, shown in Fig.~\ref{fig:IsingResults}(b-e). 
At every $|D|/J$ studied, $\chi_z$ exhibits a sharp peak that grows and narrows with increasing linear system size $L$, see Fig.~\ref{fig:IsingResults}b for $D/J = -0.05$. 
This peak position scales as $|T_{\rm max}(L) - T_c|\propto L^{-1/\nu}$, where $\nu=1$ is the Ising correlation length critical exponent, as shown in the inset of Fig.~\ref{fig:IsingResults}b. 
This exponent is obtained at each anisotropy value $D<0$.
It is interesting to notice that also the full magnetic susceptibility $\chi$, shown in Fig.~\ref{fig:IsingResults}c, has a similar shape to $\chi_z$.  

Near the critical point, we expect the peak height to scale as $L^{7/4}$ and its width as $L^{-1}$. This can be verified by a scaling plot at all finite simulated anisotropies. One example is given in Fig.~\ref{fig:IsingResults}d. Furthermore, in Fig.~\ref{fig:IsingResults}e, we observe that the susceptibility peak position approaches the well-known Ising limit $k_BT_c/J\approx2.27$ at very large $|D|/J$ -- a good sanity check that our model, simulation, and analysis reproduce the results of the known limits on the Ising side. As $|D|/J\to0$, we observe the susceptibility peak position tending towards zero but very slowly. On the same plot, we also see that the transition temperatures obtained from Binder cumulants agree with the peak maxima of the largest simulated lattices. Therefore, the susceptibility peak is a sensitive and accurate diagnostic for identifying the Ising transition universality class from Monte Carlo simulations, as well as for pinpoint $T_c$. We note that a very fine temperature scale near the peak is needed for an accurate determination of the peak height and, thus, also scaling relations.

For intermediate values of the anisotropy, such as $D/J = -0.2$ shown in Fig.~\ref{fig:IsingResults}f, the specific heat clearly shows the logarithmic divergence associated with Ising criticality. For smaller $D/J$, see two things. Firstly, we report stronger finite size deviations. Besides that, a second feature in the form of a `bump' seems to develop. This feature appears at $k_BT/J\simeq2/3$ and is consistent with a Heisenberg model type peak, originating from the commencement of short-range correlations buildup, in an otherwise disordered phase. This is also why the bump is not observed when $k_BT_c/J>2/3$, corresponding to $|D|/J\gtrsim 0.05$. To verify whether the bump could dominate an experimental observation of the specific heat, we introduce a fitting model for the specific heat (per spin), given by
\begin{align}
    C(T,L) =& C_{\rm reg}(T)\;-\;A\ln\sqrt{t'^2+(\kappa/L)^2}\\
    &+\;B\,\frac{t'}{\sqrt{t'^2+(\kappa/L)^2}},  \qquad t' =t-\frac{s}{L}\,.
\end{align}
Here, $C_{\rm reg}(T)=\sum_{k=0}^{N_P-1}c_k\,\mathcal T_k(x)$ is a Chebyshev series on the fit window $[T_{\rm lo},T_{\rm hi}]$, with $x=2(T-T_{\rm lo})/(T_{\rm hi}-T_{\rm lo})-1$. We used $N_P=9$ for windows wider than $0.5\,J/k_B$ and 7 otherwise. $t=(T-T_{c})/T_{c}$ is the reduced temperature and the singular terms then depend on temperature and system size through $tL$ (Ising, $\nu=1$). Near the transition, $\kappa$ rounds the log off at $|t|\sim\kappa/L$. $s$ shifts the pseudo-critical temperature, $T_c(L)=T_c(1+s/L)$. At the center of the rounder logarithm, $C_{\max}(L)-C_{\rm reg}=A\ln(L/\kappa)$, which gives logarithmic system size dependence, as expected. $A$ and $B$ are fitting parameters. This is an interpolation form with the right limits, not the exact (Ferdinand–Fisher) scaling function. Therefore, in the thermodynamic limit, we have $C_\infty=C_{\rm reg}-A\ln|t|+B\,\mathrm{sign}(t)$, which we plot in Fig.~\ref{fig:IsingResults}h. Evidently, at very small anisotropies, the Heisenberg bump can overshadow the Ising type peak, rendering the specific heat a less useful tool for determining the critical temperature and type of transition at it from experiment. 

Finally, we verify that both the paramagnetic and ferromagnetic phases exhibit an exponentially decaying connected correlation function. 

Our study can be directly compared to some recent results from Torelli and Olsen who do a smaller-scale Monte Carlo study on the Ising side \cite{torelli2019calculating}. Our simulation results agree with theirs qualitatively but we believe that our results provide a more quantitatively accurate description, especially at small anisotropies, due to our extensive study of the convergence of results and size-dependence. Furthermore, they focus on obtaining a single empirical formula, which reproduces the asymptotic Ising limit and in the same time captures the near-isotropic behavior. Their approach suggests $T_c\propto (|D|/J)^{1/4}$ near the Heisenberg point, whereas we claim that the critical temperature falls of strictly inverse-logarithmically.

\subsection{XY side}
\label{Sec:ResultsXY}

\begin{figure*}[t]
    \centering
    \includegraphics[width=\linewidth]{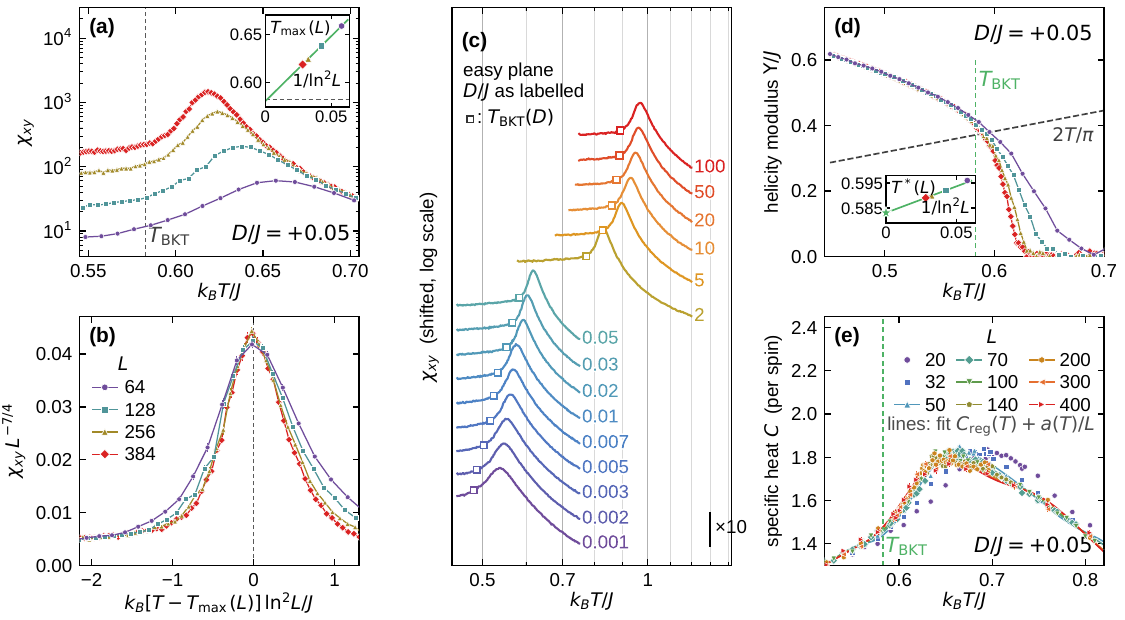}
    \caption{Monte Carlo results for XY anisotropy ($D>0$). \textbf{a.} The in-plane component of the magnetic susceptibility $\chi_{xy}$ diverges near the transition temperature and the maximum approaches the result from the helicity crossing (dashed line). The inset shows that the temperature at peak changes position as $1/\ln^2L$. \textbf{b.} Rescaling according to the BKT class collapses the different curves. \textbf{c.} $\chi_{xy}$ curves for selected anisotropies at the largest system size ($L=512$) with the results from the helicity crossings denoted with open squares. \textbf{d.} The helicity modulus, obtained numerically through Eq.~\eqref{Eq:Helicity} as a function of temperature takes the value $2k_BT/\pi$ at the transition, defining a finite size BKT temperature $T^*$. The inset shows that $T^*$ also scales with system size as $1/\ln^2 L$. \textbf{e.} The temperatre of the specific-heat maximum stays above the transition temperature and lacks any identifiable special features. }
    \label{fig:XYresults}
\end{figure*}

\begin{figure*}[t]
    \centering
    \includegraphics[width=\linewidth]{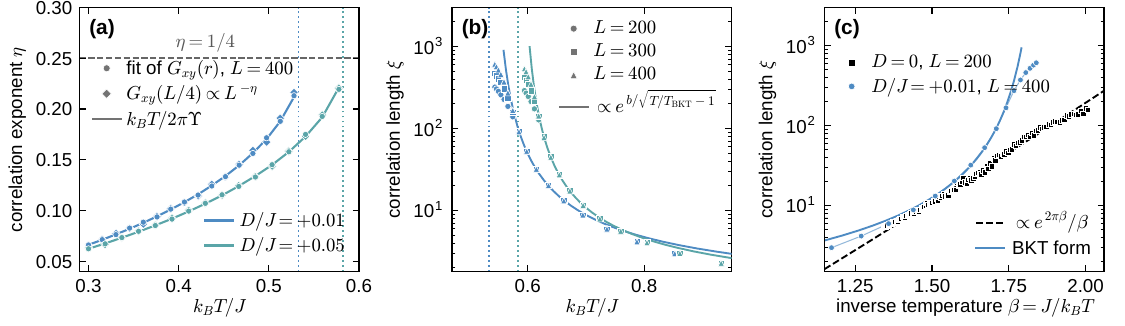}
    \caption{\textbf{a.} In the low-temperature BKT phase, the spins have algebraic long-range order $G_{xy}(r) \propto r^{-\eta}$. We can extract the exponent $\eta(T)$ by fitting $G_{xy}(r)$ or by solving $G_{xy}(L/4) \propto L^{-\eta}$. Both coincide with $k_BT/2\pi\Upsilon$, as is shown in this figure, for $D/J=0.01$ and $0.05$.
    \textbf{b.} Above the BKT transition, the correlations decay exponentially with a correlation length $\xi \propto e^{b/\sqrt{T/T_{\rm BKT}-1}}$. Here, we extract $\xi(T)$ from fitting $G_{xy}(r)$. For values of $T$ where the correlation length is converged up to samples of size $L=400$, we fit $\xi(T)$ with the expected shape, where $T_{\rm BKT}$ is obtained from the helicity crossings (see Fig.~\ref{fig:XYresults}). 
    \textbf{c.} Comparison between the temperature dependence of the correlation length in the paramagnetic phase in the isotropic limit and for small but finite $D/J$. The correlation lengths are obtained independently at each point from fitting of an exponential function to the numerically obtained distance-correlation curves.}
    \label{fig:correlation_xy}
\end{figure*}

For $D>0$, conventional magnetic order does not exist and so we cannot identify an order parameter. However, the second derivatives of the free energy can still provide insight to the transition type and whether a quasi-long-range order persists at small anisotropies. Namely, we focus on the in-plane magnetic susceptibility $\chi_{xy}$, the specific heat, the spin-spin correlations, and also the helicity modulus.

We found that the helicity modulus gave the most reliable results for $T_{\rm BKT}$. To obtain it, at each anisotropy and system size we plot the helicity modulus, which is defined as the response of the system to a twist of the easy-plane spin angle. This can be probed by calculating the spin current along the direction $\mu = x,y$,
\begin{align}
    I_\mu=
    \sum_{\langle ij\rangle\parallel\mu}\big(S_i^xS_j^y-S_i^yS_j^x\big).
\end{align}
The helicity along direction $\mu = x,y$ is given by the expectation value of the $XY$ energy minus the spin current,
\begin{align}
    \Upsilon_\mu = \frac{J}{N}
    \Big\langle
    \sum_{\langle ij\rangle\parallel\mu}
    \big( S_i^xS_j^x+S_i^yS_j^y \big)
    \Big\rangle-\frac{J^2}{Nk_BT}\big\langle I_\mu^2\big\rangle.
\end{align}
The total helicity is given by the average over the two directions,
\begin{align}
    \Upsilon = \frac{1}{2} \left( \Upsilon_x+\Upsilon_y \right).
    \label{Eq:Helicity}
\end{align}
Much like the Binder cumulant for the Ising side, we find the helicity modulus $\Upsilon$ to provide an accurate estimation of the BKT transition temperature, given by the self-consistent relation
\begin{align}
    \Upsilon(T_{\rm BKT}) = \frac{2}{\pi} k_BT_{\rm BKT}.
\end{align}
For finite size systems, the position of this crossing increases with $1 / \log^2 L$, as shown in the inset of Fig.~\ref{fig:XYresults}d.

Both the total susceptibility $\chi$ and the in-plane susceptibility $\chi_{xy}$, calculated from fluctuations of the corresponding magnetization magnitudes, develop pronounced peaks that diverge with increasing system size. We find approximately the same values for both presented susceptibilities, down to small anisotropies as well, signaling for a predominantly in-plane spin ordering. At $T_{\rm BKT}$, we find that the peak height scales as $L^{7/4}$ up to logarithmic corrections, as expected for a BKT type transition. Hence, rescaling the in-plane susceptibility for a given anisotropy collapses all peaks approximately in the same point. This is showcased in Fig.~\ref{fig:XYresults}b where $\chi_{xy}L^{-7/4}$ is plotted against $(T-T_{\max})\ln^2L$. Across the anisotropies studied, the susceptibility maximum tracks the variation of $T_{\rm BKT}$ with $D/J$, although its position on finite lattices lies systematically above the helicity-modulus estimate. Even though both the helicity-modulus estimate the the susceptibility peak position scale as $1/\ln^2L$, the helicity-modulus crossing is significantly more accurate at smaller system sizes, including the ones studied here. Extrapolating the peak position to $L\to\infty$ using the observed logarithmic shift brings the two estimates into agreement. This makes the helicity modulus a more robust method for obtaining the critical temperature.

The specific heat exhibits a broad maximum slightly above $T_{\rm BKT}$ with no indication for divergence with system size. As the anisotropy decreases, the specific-heat maximum on the XY side evolves smoothly into the broad peak of the isotropic Heisenberg model at $k_BT/J\simeq2/3$, as depicted in Fig.~\ref{fig:pd1}. Unlike the specific heat on the Ising side, here we do not observe peak coexistence. This leads us to the conclusion that the specific heat peak simply tracks the approximate temperature, at which short-range Heisenberg correlations appear, from $O(2)$ to $O(3)$ spins. We find that no additional information about the transition can be extracted from the specific heat.

So far, we have seen indicators that a thermal fluctuation induced transition takes place at all studied anisotropies, down to $D/J=10^{-3}$. However, we need to also confirm algebraic decay of spin-spin correlations $G({\bm r})=\langle\bm{S}({\bm x})\cdot\bm{S}(\bm{x}+{\bm r})\rangle$ below the transition before classifying the transition as BKT type. We find precisely this at all studied anisotropies. Close to the isotropic limit, a power law over the accessible distances becomes difficult to distinguish from the slow and system-size-exceeding decay of correlations in a disordered Heisenberg magnet. We therefore compare the temperature dependence of the correlation length $\xi$ for $D=0$ and $D/J=0.01$ above the transition. At $D=0$, we recover the known exponential growth of $\xi$ with the inverse temperature \cite{yao2025asymptotic}. At $D/J=0.01$, however, our data clearly departs from the isotropic behavior and is consistent with the BKT form from Eq.~\eqref{eq:xi_T_XY}, signaling for a quasi-long-range order with algebraic decay at low temperatures. This is illustrated in Fig.~\ref{fig:correlation_xy}c. Together with the results from the helicity modulus and the second derivatives of the free energy, our findings strongly support the existence of a BKT phase at low temperatures for all studied $D>0$.

Finally, we study the algebraic decay exponent $\eta$. We determine it from fitting the correlations below $T_{\rm BKT}$ to an algebraic function and compare it to the known result $\eta(T,D/J)=k_BT/2\pi\Upsilon(T,D/J)$. We find the curves to match exactly, as shown in Fig.~\ref{fig:correlation_xy}a. Furthermore, we observe that $\eta$ scales with the anisotropy strength in a manner, which is consistent with predictions from the SCHA result for the spin stiffness, Eq.~\eqref{eq:spin_stiffness_SCHA}.

\section{Comparison of Results}
\label{Sec:ResultsComparison}

\begin{figure*}[t]
    \centering
    \includegraphics[width=\linewidth]{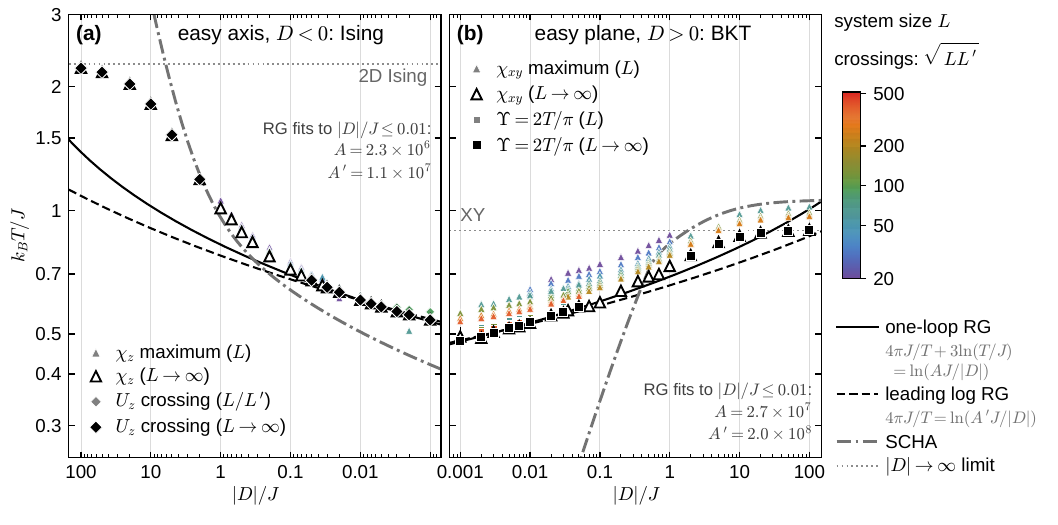}
    \caption{The critical temperature for the Ising transition ($D<0$) and the BKT transition ($D>0$) from Monte Carlo simulations, compared with analytical estimates from SCHA and RG. The horizontal axis is logarithmic. 
    For the numerical results, we show finite size and $L\rightarrow \infty$ extrapolations for the transition temperature based on the Binder cumulant, helicity modulus, and spin susceptibility.
    On either side, the resulting critical temperatures can be fitted accurately with the RG form. 
    On the XY side, the plotted SCHA curve corresponds to the spin stiffness crossing temperature above $D/J\sim0.5$ and the temperature at the SCHA solution endpoint below.}
    \label{fig:MainFigure}
\end{figure*}

Fig.~\ref{fig:MainFigure} summarizes the phase diagram on both sides of the isotropic point. We plot the transition temperatures against $|D|/J$ on a logarithmic scale, together with the RG and SCHA estimates. At large anisotropy, the Monte Carlo results approach the square-lattice Ising limit, $k_BT_c/J\simeq 2.27$, for $D<0$ and the planar XY limit, $k_BT_{\rm BKT}/J\simeq 0.89$, for $D>0$. As $|D|/J$ decreases, both transition temperatures slowly decrease. Down to the smallest anisotropy studied, $|D|/J=10^{-3}$, their dependence on $|D|/J$ is consistent with the leading RG prediction from Eq.~\ref{eq:Tc_RG} on both the easy-axis and easy-plane sides.

On the easy-axis side, the maxima of $\chi_z$ and the crossings of the longitudinal Binder cumulant give indistinguishable estimates of $T_c$ on the scale of Fig.~\ref{fig:MainFigure} after extrapolation to $L\to\infty$. The one-loop RG curve and its leading-logarithmic approximation both follow the Monte Carlo results closely for $|D|/J\lesssim 0.1$. The SCHA also gives a good account of $T_c$ over an intermediate range extending from $|D|/J\simeq 10^{-2}$ through anisotropies of order unity and up to $|D|/J\sim 10$.

On the easy-plane side, the finite-size estimates from the maxima of $\chi_{xy}$ lie systematically above those from the helicity-modulus crossings. The difference is visible over a wide range of $D/J$ and decreases slowly with increasing $L$. Nevertheless, the two extrapolations agree in the thermodynamic limit, with the helicity modulus requiring the smaller finite-size correction. As on the easy-axis side, the one-loop RG curve and its leading-logarithmic approximation describe the weak-anisotropy data well. The numerical SCHA gives a substantially different curve on this side. Its characteristic temperature $T^*$ marks the loss of a self-consistent solution with positive spin stiffness. The harmonic treatment omits vortex unbinding and thus gives a distinct temperature scale from the $T_{\rm BKT}$ obtained from numerical calculations. What we find practically useful is to use the SCHA renormalized spin stiffness in the universal jump condition, which gives a much more accurate transition temperature estimate, but it requires $T_{\rm BKT}<T^*$, which is only satisfied for $D/J\gtrsim0.5$.

\begin{figure}
    \centering
    \includegraphics[width=\linewidth]{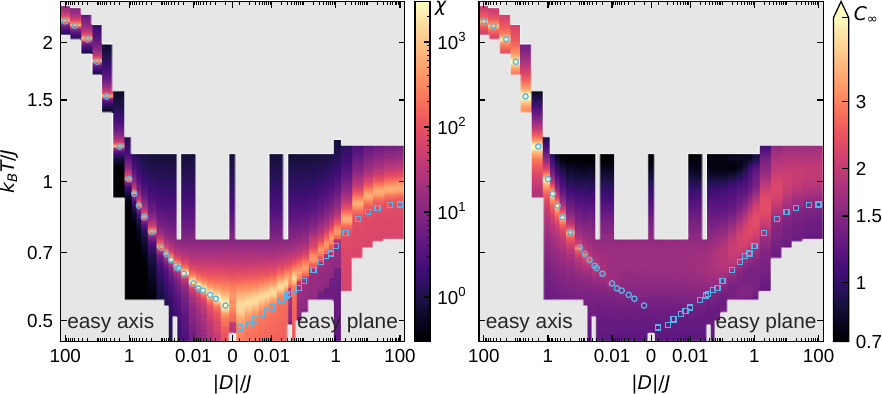}
    \caption{A summary plot of the two observable second derivatives of the free energy, the susceptibility $\chi$ (left, for $L=512$) and specific heat $C$ (right, extrapolated to $L=\infty$, compared to the transition temperatures (blue circles) in the thermodynamic limit.}
    \label{fig:chi_c_combi}
\end{figure}

The susceptibility and specific-heat maps in Fig.~\ref{fig:chi_c_combi} show how these transition lines appear in the thermodynamic observables. The susceptibility maxima track the respective phase boundaries on both sides, with the finite-size displacement most pronounced on the easy-plane side. The specific heat distinguishes the two cases. For $D<0$, the sharp Ising peak follows $T_c$, while at weak anisotropy a second, broader maximum remains near the isotropic Heisenberg value $k_BT/J\simeq 2/3$. On finite lattices this broad maximum can exceed the Ising peak, in which case the global maximum of $C$ lies above $T_c$. For $D>0$, we resolve only one broad maximum. It lies above $T_{\rm BKT}$ and evolves continuously toward the Heisenberg maximum as $D/J$ decreases. Thus, near the isotropic point, the dominant specific-heat feature on either side can reflect the buildup of short-range correlations even as the transition temperature continues to fall.

\section{Conclusion}

We have determined the phase diagram of the classical square-lattice Heisenberg ferromagnet with single-ion anisotropy by combining analytical estimates with large-scale Monte Carlo simulations. Our main results are that the low-temperature ordered or quasi-ordered phases persist for arbitrarily small anisotropies and that, for either sign of $D$, the transition temperature remains on the exchange scale throughout the simulated range. Even at $|D|/J=10^{-3}$, where the anisotropy energy is three orders of magnitude smaller than the exchange energy, both $k_BT_c$ on the easy-axis side and $k_BT_{\rm BKT}$ on the easy-plane side remain on a scale, comparable to $J$. This ordering of the relevant energy scales is consistent with the weak-anisotropy RG prediction that the transition temperature vanishes logarithmically towards the isotropic limit \cite{irkhin1998thermodynamics,irkhin1999kosterlitz}. It is also consistent with recent experimental measurements of the transition temperature on the XY side \cite{Cheon2025Dec} and the Ising side \cite{Kim2019}. The explanation for the extremely slow critical temperature decay with decreasing anisotropy is that nearest neighbor exchange interactions correlate spins over an increasingly large area, which allows for even a small single-ion anisotropy to select the preferred orientation of an entire correlated region. A consequence of this is that for clean simulation results, it is desirable to use systems with linear size at least of the order of the correlation length.

The sign of $D$ determines how thermal fluctuations destroy the low-temperature phase. For $D<0$, the out-of-plane susceptibility, specific heat, and Binder cumulant identify an Ising transition between a ferromagnetic and a paramagnetic phase. For $D>0$, the helicity modulus and the algebraic decay of spin correlations support a BKT transition out of a phase with quasi-long-range order. Out-of-plane fluctuations reduce the helicity modulus and lower the temperature of the transition. On both sides, short-range correlations produce a broad specific-heat maximum near the isotropic limit, which can remain well above the transition.

The persistence of order at `high' temperatures for extremely weak anisotropy has significant consequences for experimental systems \cite{Kim2019,Cheon2025Dec,huang2017layer}. After all, real materials have disorder, and since the single-spin anisotropy is determined by the local crystal environment one cannot exclude anisotropy disorder \cite{Tartaglia2020,le2024tuning}. For a material close to the isotropic Heisenberg limit, this would suggest a coexistence regime of Ising and BKT order. Such a regime has been found theoretically in the disordered exchange-anisotropic XXZ model \cite{vendittiPhenomenologicalXXZModel2023}. The precise phase diagram for single-spin anisotropy disorder is still an open question. In addition, in a real monolayer the in-plane anisotropy could break its rotational symmetry, stabilizing true long-range order at very low temperatures \cite{Cheon2025Dec}.

Similarly, while isolated monolayer van der Waals magnets have been realized, they can also be stacked into bulk 3D systems or any type of heterostructure \cite{Geim2013,GongZhang2019,gibertini2019magnetics}. In a 3D stack, interlayer coupling would directly stabilize Heisenberg order. However, thanks to only the very weak suppression of the critical temperature for small anisotropy in 2D, this suggests the phase diagram for coupled layers will not be that different from bulk 3D systems -- despite the critical behavior belonging to a completely different universality class! A possible extension is to include anisotropic interlayer coupling to realize an extension of the Anisotropic Next-Nearest-Neighbor Ising (ANNNI) model, that famously hosts a devil's staircase phase diagram \cite{Selke1988,BakVonBoehm1980}.

In addition to stacking, we can also look at antiferromagnetic Heisenberg coupling. On a square lattice the resulting phase diagram is expected to remain the same, but on different lattice geometries this might lead to very unconventional behavior. In particular, the triangular lattice antiferromagnetic Ising model has exponential ground state degeneracy, \cite{Wannier1950} and the triangular lattice XY antiferromagnet has in addition to the BKT transition a chirality breaking transition \cite{MiyashitaShiba1984}. Given that many Van der Waals materials are hexagonal, it would be interesting to investigate the full single-spin anisotropy model in this geometry \cite{MelchyZhitomirsky2009}.

From disorder, interlayer coupling and different lattice geometries: these extensions show the richness of the single-spin anisotropic Heisenberg model.

\begin{acknowledgments}

We thank A. F. Morpurgo for his useful comments. This research was funded by the SNSF via Starting Grant TMSGI2\_211296. Claude was used to help debug the Monte Carlo simulation code, and to help organize references.

\end{acknowledgments}

\newpage
\appendix

\end{document}